# ASIM: An atomic-scale simulation framework for ion irradiation on multi-dimensional materials

**Ke Xu[a], Wenjin Gao[a,b], Guang-Hong Lu[b], Miao Zhou[a,b,c,*]**

[a] Hangzhou International Innovation Institute, Beihang University, Hangzhou 311115, China

[b] School of Physics, Beihang University, Beijing 100191, China

[c] Tianmushan Laboratory, Beihang University, Hangzhou 311115, China

* Corresponding author: mzhou@buaa.edu.cn

## Abstract

As ion irradiation techniques have increasingly extended from three-dimensional (3D) bulk targets to low-dimensional nanomaterials, there is a growing need for developing an efficient tool capable of simulating ion irradiation for materials of different dimensionalities. Here, we present a general framework ASIM (Atomic-scale Simulation on Ion Irradiation of Matter) to achieve full-cascade ion irradiation simulations of multi-dimensional systems, ranging from micrometer-scale 3D bulk to nanoscale two-dimensional (2D) one-dimensional (1D) and zero-dimensional (0D) structures, as well as their combined geometries. Based on binary collision approximation (BCA), ASIM describes both nuclear and electronic stopping, and simultaneous collision is also explicitly included. Importantly, ASIM offers a high degree of flexibility with a modular design, allowing variable displacement thresholds and customized irradiation conditions. The predictive accuracy is demonstrated by systematic comparisons with available experimental results and molecular dynamics calculations for irradiation of silicon, free-standing/supported graphene, carbon nanotube and fullerene with various incident ions, showing excellent agreement. We expect the developed framework to provide an attractive and versatile platform for interpreting, optimizing and designing irradiation-driven defect engineering strategies in emerging nanoscale materials and devices.

# Program summary

Program Title: ASIM

CPC Library link to program files:

Licensing provisions: GPLv2

Programming language: Julia

Supplementary material: Supplementary material is available.

Nature of problem: An integrated framework for ion irradiation simulation on multi-dimensional materials; compute energy transfer of each collision; treat materials with scales from nanometers to micrometers; describe complex irradiation scenarios.

Solution method: Nuclear stopping is solved based on BCA, and electronic stopping by a semiempirical model; simultaneous collision is explicitly included; static or dynamic mode can be used when loading target atoms; the framework is constructed with a modular design with high flexibility, being able to describe various scenarios.

# 1. Introduction

The ion irradiation technique, such as ion implantation, has served as the cornerstone of semiconductor industry, e.g., in silicon (Si) based field effect transistors (FETs) [1,2]. Unlike diffusion-based processes, ion implantation offers superior control over the depth and concentration of dopants by independently tuning the incident ion energy and fluence, which has been widely employed in the property modification of materials and the scaling of integrated circuits [3,4]. Standard applications range from the formation of shallow junctions in planar complementary metal-oxide-semiconductor (CMOS) devices to the more complex conformal doping required in modern three-dimensional (3D) architectures, such as FinFETs [5,6]. Meanwhile, high-dose ion irradiation enables advanced device fabrication, most notably the “Smart Cut” process for preparing silicon-on-insulator (SOI) wafers [7,8]. Besides, ion irradiation is also broadly applied for radiation hardness testing of nuclear and space-grade electronics [9,10].

With the miniaturization of electronic/optoelectronic devices, the landscape of materials science has rapidly expanded from 3D bulk to low-dimensional systems during the past years. Representative examples include the two-dimensional (2D) materials, including but not limited to, graphene, hexagonal boron nitride (*h*-BN), transition-metal dichalcogenides (TMDs) and MXenes, the one-dimensional (1D) structures such as carbon nanotubes (CNTs), nanowires and nanoribbons, as well as the zero-dimensional (0D) structures like fullerenes, nanoclusters and quantum dots. These systems exhibit extraordinary electronic, optical and mechanical properties governed by quantum confinement, and cannot be interpolated from properties of the 3D bulk counterparts [11–14]. In this nanoscale regime, the role of ion irradiation should be understood from an atomic scale rather than macroscopically [15–18]. Recent advancements have demonstrated the unique potential of focused ion beams (FIB) for precise tasks that were previously inaccessible:

Fabricating nanopores for next-generation DNA sequencing [19] or molecular filtering [20], tuning the electronic properties of nanomaterials via controlled defect generation [21–23], and deterministically generating single defects or implanting single atoms to create quantum emitters [24]. These achievements demand a granular understanding of ion-solid interactions, as in atomically thin layers, tiny difference in defect configuration can translate into significant difference in physical properties and device performance. As an example, in nanopore-based DNA sequencing, the precise edge morphology of irradiation-generated pores critically determines the measured current signals [19].

Although the ion irradiation technique has been implemented for decades, capturing the full dynamics of irradiation process and understanding the fundamental mechanism of irradiation response at an atomic scale present a formidable challenge [16]. Experimental approaches often rely on extensive trial-and-error, which is costly and shows poor reproducibility. For instance, the characterization techniques including transmission electron microscopy (TEM) and secondary ion mass spectrometry (SIMS) [25] are inherently post-facto, making it difficult to capture the real-time dynamic evolution of collision cascades. Consequently, theoretical modeling becomes indispensable. So far, various methods have been employed to simulate the ion irradiation of different material systems. *Ab initio* molecular dynamics (AIMD), which relies on density functional theory (DFT) for energy and force calculations, offers high accuracy but is computationally restricted to small systems (~100 atoms) and picosecond timescales. It is most suitable for single displacement/knock-on events and therefore has been used to determine the displacement threshold energies [26,27], rather than to simulate the full collision cascade or continuous irradiation. By utilizing efficient empirical interatomic potentials to describe atomic interactions, classical molecular dynamics (MD) scales more favorably and has successfully elucidated the defect production mechanisms in specific scenarios, including ion irradiation on free-standing/supported 2D materials [23,28–35] or cascades induced by high-energy primary knock-on atom (PKA) in bulk materials [9,36]. Nevertheless, MD is still computationally unaffordable when thousands of repeated runs with large irradiation fluences are required for statistically significant results. Moreover, for ion implantation into micrometer-scale 3D bulk targets, the number of involved atoms can exceed $10^9$, making even a single MD run infeasible with energies above ~100 keV. Furthermore, as developing reliable empirical interatomic potentials is rather time-consuming, the existing potentials cover only a limited set of element combinations, which restricts the applicability of MD across a wide range of materials.

To address these scalability limitations, the binary collision approximation (BCA) has become an effective and computationally efficient approach for ion irradiation simulations. By approximating ion-material interactions as a sequence of independent binary collisions and employing displacement threshold energy ($E_{\mathrm{d}}$) to decide whether a lattice atom is displaced, the BCA approach drastically simplifies the underlying many-body dynamics and significantly reduces the computational time, thus enabling rapid simulations of realistic material targets and highly repeated irradiation processes. Historically, in 3D bulk materials, the primary goal of irradiation simulations has been focused on the spatial distributions of ions and damages. Many BCA codes have been developed to address this need. The codes based on the amorphous-material assumption and the Monte Carlo target search algorithm, such as SRIM [37]/TRIM [38], TRIDYN [39], and IM3D [40]/TRI3DYN [41], have successfully reproduced the implantation depth profiles at sufficiently large incident angles, but they inherently miss the crystal-lattice effects such as channeling and anisotropic displacement of atoms. In contrast, crystal-based BCA codes like MARLOWE [42], IMSIL [43], and Crystal-TRIM [44] explicitly account for the lattice structures, but are mainly tailored for specific bulk crystals (e.g., Si, SiC) and are not readily extendable to low-dimensional systems, where the fine structures of irradiation-induced defects play a crucial role in determining the physical properties. Moreover, as these codes are typically controlled via fixed input options rather than programmable interfaces, it is difficult for users to describe the real irradiation conditions, such as direction- or environment-dependent displacement energy criteria. Recently, a specialized Python code, I2DM [45,46], has been introduced for ion irradiation on 2D materials, which is capable of accurately and efficiently modeling irradiation-induced defect formation in 2D structures such as graphene and $MoS_2$ [47,48], but its focus on isolated planar layers limits its wide applicability to a broader range of low-dimensional materials. For instance, in supported 2D systems, the underlying substrate could introduce substantial backscattering and secondary recoils that may significantly affect the defect production in the overlayer. Besides, for 1D nanostructures like CNTs, the $E_{\mathrm{d}}$ depends strongly on the displacement direction, so that the assumption of a uniform $E_{\mathrm{d}}$ could lose predictive accuracy.

In this contribution, we present a general framework ASIM (Atomic-scale Simulation on Ion Irradiation of Matter), an open-source BCA-based simulation platform developed in the high-performance Julia language [49]. Strikingly, ASIM meets the demands of handling realistic-scale systems while maintaining atomically resolved descriptions of structural evolution under ion irradiation, enabling simulations across multi-dimensional materials. Benefiting from Julia’s modern design and ease of use, ASIM is built as a highly flexible platform, on which users can customize irradiation conditions or displacement threshold rules through brief Julia functions. The predictive accuracy of ASIM is validated for multi-dimensional materials under ion irradiation. For the 3D target, the simulated ion depth distributions of B dopants in Si are in excellent agreement with the available SIMS measurements under various irradiation conditions; For the low-dimensional scenarios, including 2D free-standing and supported graphene, *h*-BN, 1D CNT as well as 0D fullerene, ASIM outputs close defect yields as MD simulations. These features render ASIM a desirable toolset for simulating the ion irradiation on multi-dimensional materials and designing/optimizing the operating performance of electronic nanodevices and components with diverse functionalities.

## 2. Methodology and implementation

### *2.1. Architecture of ASIM*

Figure 1 presents the overall workflow of the developed framework ASIM, which includes a central *transport & cascade solver* module, three *input* modules (target material, parameters and scenario), and an *output* module (monitor & output). Given the user-defined target structures and irradiation settings, ASIM performs the irradiation simulation by repeatedly applying the central *transport & cascade solver*, which updates the target state until the desired ion fluence $\Phi$ is reached. Around this central module, several lightweight front-end modules organize all input and control how the solver is called.

On the input side, the *target material* module constructs multi-dimensional targets. It can generate ideal crystalline structures directly from lattice vectors, or import arbitrary atomic configurations from external structure files, allowing 3D bulk, 2D layers, 1D/0D nanostructures and their combinations to be treated with the same fashion. The *parameters* module specifies the global irradiation options, such as the impact parameter criterion $p_{\text{max}}$, periodic boundary conditions, and the displacement threshold energy $E_{\text{d}}$. For $E_{\text{d}}$, users may choose a constant value for each element species of the target, or provide custom rules in the form of Julia functions that define $E_{\text{d}}$ as a function of atomic position, recoil direction, or local environment. The *scenario* module defines the irradiation conditions, including the incident ion species, energy, fluence, incident direction and impact positions, independent versus sequential irradiation modes, and the output control. It allows users to script complex irradiation workflows via Julia functions, such as multi-step, mixed-species or energy-ramping sequences. Lastly, the *monitor & output* module reads the target state and writes out the quantities of interest, including the structural evolution of irradiated target for visualization, the spatial distribution of defects, and the statistics on generated defects. Likewise, in addition to these built-in outputs, users may define their own Julia analysis functions to compute customized observables or accumulate problem-specific statistics during or after the simulation.

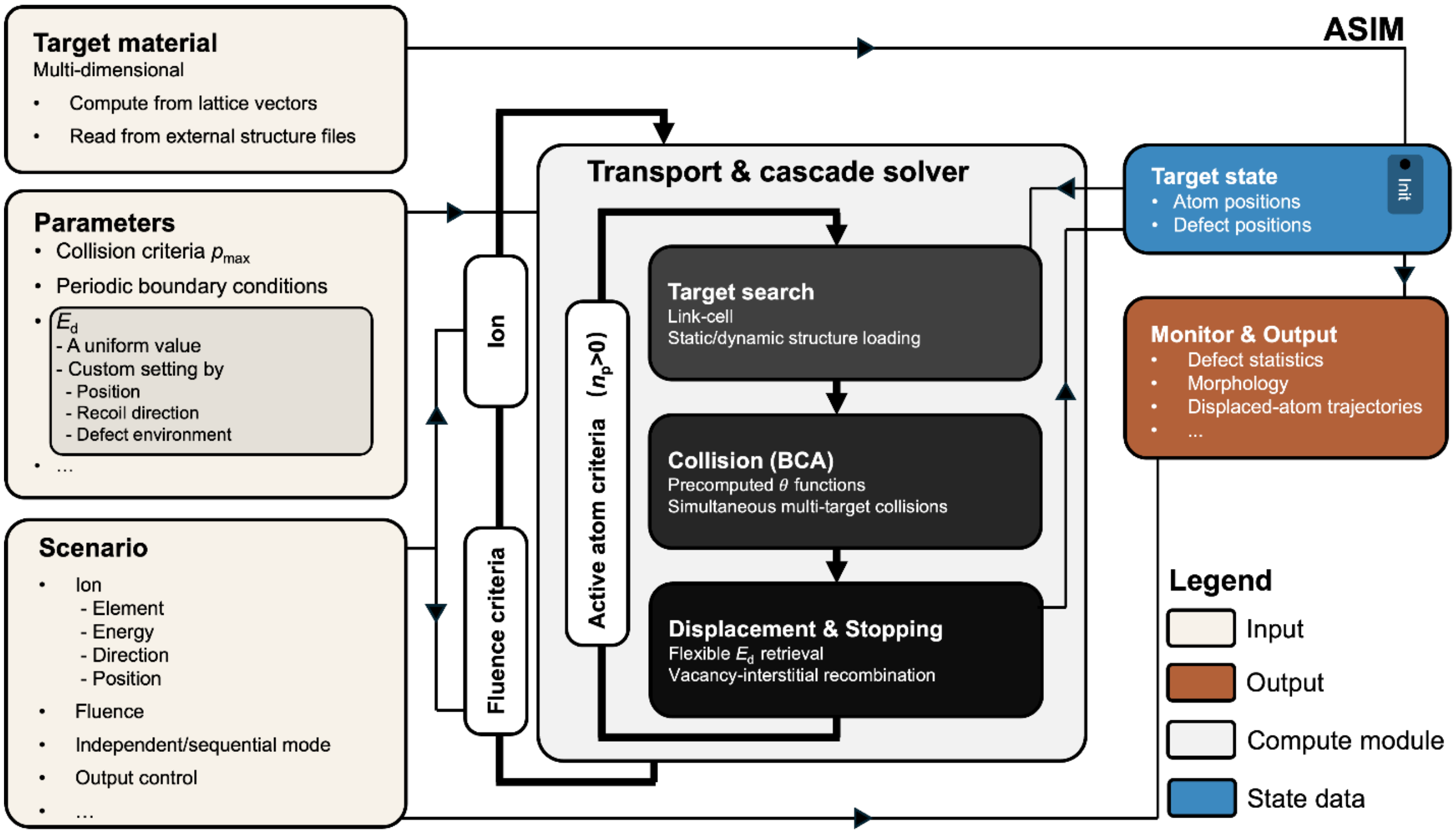

**Fig. 1.** Overall architecture of ASIM. The central *transport & cascade solver* module updates the shared target state (atom and defect positions) under the control of user-side modules including *target material*, *parameters* and *scenario*, while the *monitor & output* module reads the target state to generate defect statistics, morphology, trajectories of displaced atoms, etc. $n_p$ in the *transport & cascade solver* module denotes the number of active atoms in the material. For clarity, only representative options are shown in each block.

## ***2.2. Algorithms in transport & cascade solver***

In ASIM, the *transport & cascade solver* module advances irradiation events in an event-driven manner. Starting from an incident ion, the solver repeatedly identifies atoms with a kinetic energy exceeding the stopping threshold (the current projectiles or recoils, i.e., active atoms) and performs binary collision calculations, updating the atoms’ trajectories and transferring energy to the target atoms. This process is iterated until all projectiles and recoils have either lost their kinetic energy below the transporting threshold or have left the simulation box, at which point the cascade naturally terminates. In each loop of *transport & cascade solver*, every active atom undergoes three basic steps: (1) Searching for candidate target atoms, (2) performing BCA collisions with selected target atoms, and (3) applying stopping and displacement criteria to update the target state and decide whether the atom remains active or is removed from the cascade either by stopping within the material or by leaving across a non-periodic boundary.

### *2.2.1. Target atom search*

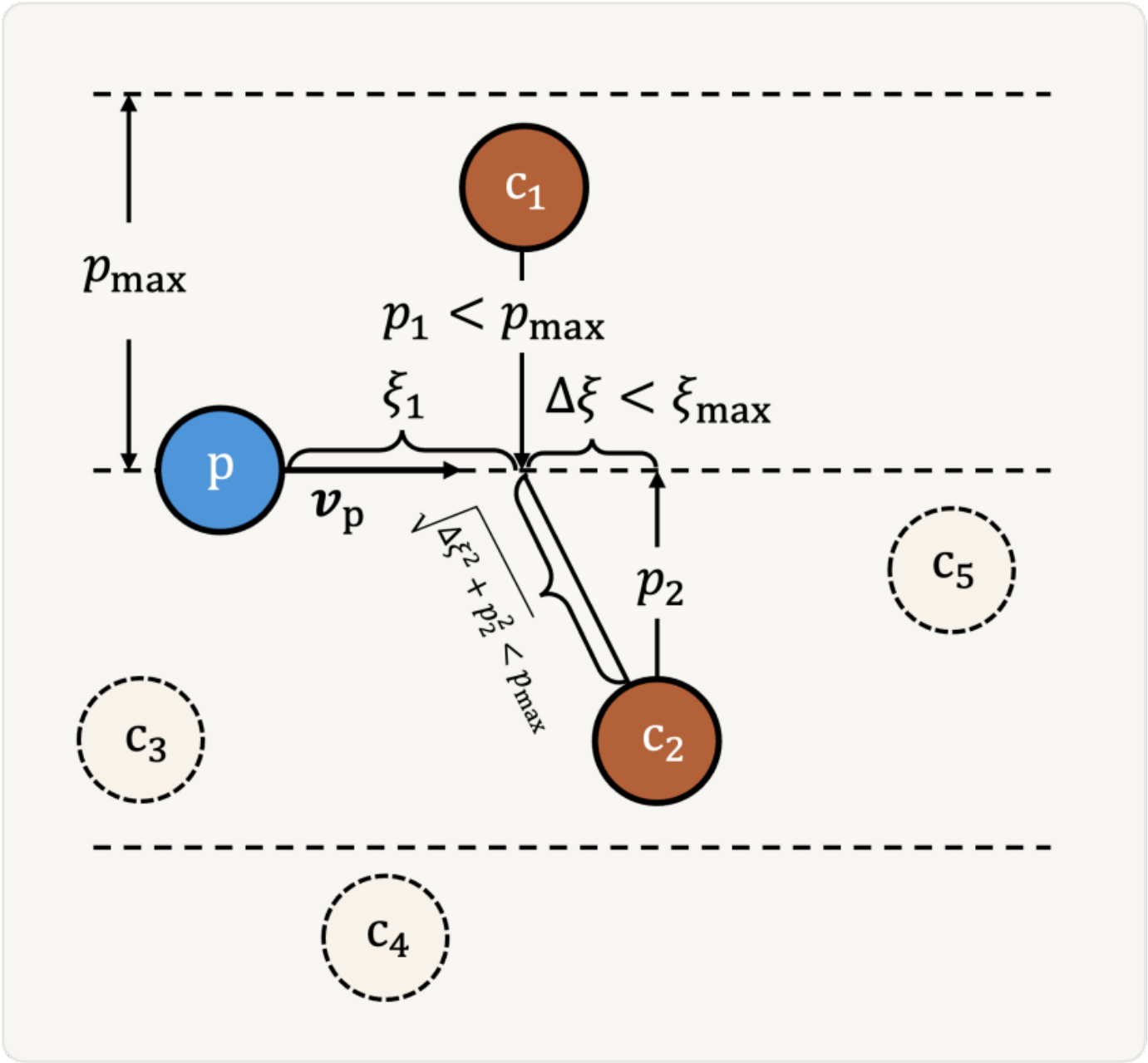

**Fig. 2.** Schematic of the multi-target search. The blue ball represents the projectile. The rest balls denote the preliminary candidates, within which the solid balls ($c_1$, $c_2$) are identified as the selected targets while the dashed balls ($c_3$, $c_4$, $c_5$) are excluded.

The search for target atoms follows the same basic philosophy as in codes such as MARLOWE [42] and I2DM [45], and is designed to support multi-target simultaneous collisions. For each active atom, the solver does not restrict itself to a single nearest neighbor, but instead collects a set of possible target atoms that may participate in the subsequent collision.

To efficiently determine an active atom from the candidate target atoms, ASIM employs a link–cell grid. In this approach, the simulation box is partitioned into rectangular cells, and each atom is assigned to a cell according to its current position. For a given active atom $\mathrm{p}$ with coordinate $\boldsymbol{r}_{\mathrm{p}}$ and velocity $\boldsymbol{v}_{\mathrm{p}}$, all atoms resided in the nearby 27 cells (excluding $\mathrm{p}$ itself) are taken as preliminary candidates. Among the candidates that satisfy,

$$(\boldsymbol{r}_j - \boldsymbol{r}_{\mathrm{p}}) \cdot \boldsymbol{v}_{\mathrm{p}} > 0, \tag{1}$$

and

$$p_j < p_{\mathrm{max}}, \tag{2}$$

the one with the minimum distance along velocity direction is identified as the nearest target (target $\mathrm{c}_1$ in Fig. 2). Here, $p_j$ is the impact parameter, representing the perpendicular distance between the $j$-th candidate and the line along the projectile’s velocity $\boldsymbol{v}_{\mathrm{p}}$. $p_{\mathrm{max}}$ is the preset criterion of $p$, and in practice is usually half of the lattice constant. $\xi_j$ is defined as the projection of the distance between projectile and its $j$-th neighbor along the projectile velocity direction. After identifying the nearest target, the simultaneous collision target atoms are selected out by [42,50],

$$\Delta\xi_{1j} = \xi_j - \xi_1 < \xi_{\mathrm{max}}, \tag{3}$$

and

$$\sqrt{\Delta\xi_{1j}^2 + p_j^2} < p_{\mathrm{max}}. \tag{4}$$

In ASIM, the selected target atoms that participate in the last collision are removed from the present target list to avoid repeated collisions [51]. Additionally, when multiple active atoms are present simultaneously, their search domains may overlap, and the same atom may be identified as a candidate target for more than one active atom. In such cases, ASIM assigns each target atom exclusively to the projectile with the highest kinetic energy and discards that target from the candidate lists of the other projectiles. This makes sure that each target atom participates in at most one collision per step.

It is worth noting that for 3D micrometer-scale target materials, a full atomistic representation may easily involve $10^9$ or more number of atoms, and keeping all atoms in ordinary computers’ memory for target searching is impractical. Besides the straightforward *static* loading mode, in which all atoms are instantiated at initialization and remain in the link–cell grid throughout the simulation, ASIM also provides a *dynamic* loading mode. In this mode, an ASIM run begins with an empty box (containing only the incident ion), and target atoms are created on the fly as the projectile moves. Specifically, the simulation box is logically divided into hexahedral cells of approximately a unit cell in size. Once the projectile crosses a cell boundary, atoms in its 27 new neighboring cells are created and the previous cells are cleared. In practice, most of these cells coincide, and only a few need to be added and a few need to be removed. The shared cells are left untouched. For the cells that do change, we do not create or delete any cell objects, because allocating and freeing memory is computationally expensive. Instead, we simply reassign the coordinates of the atoms in the old cells to new values. Defect information is considered whenever a cleared cell is reloaded. In this way, ASIM holds only a small number of atoms in memory regardless of the system size, enabling the simulation of micrometer-scale systems with modest memory while retaining the detailed atomic structures.

Thermal vibrations could have non-negligible influence on the transport of projectiles in the material [52]. In this context, the atoms’ coordinates are randomly shifted from the ideal lattice positions during target searching. With a Debye temperature $\Theta_{\mathrm{D}}$, for each atom with mass $m$, the mean-square vibrational amplitude $\sigma^2$ along each direction at temperature $T$ is evaluated within the Debye model as,

$$\sigma^2 = \frac{\hbar}{m k_{\mathrm{B}} \Theta_{\mathrm{D}}} [\frac{1}{4} + (\frac{T}{\Theta_{\mathrm{D}}})^2 \int_0^{\Theta_{\mathrm{D}}/T} \frac{x \mathrm{d}x}{\exp(x) - 1}], \tag{5}$$

where $k_{\mathrm{B}}$ is the Boltzmann constant, and $\hbar$ is the reduced Planck constant $h/(2\pi)$. For every atom loaded into the system, ASIM samples a thermal displacement $\delta \boldsymbol{r}$ from a normal distribution, i.e.,

$$\delta \boldsymbol{r} = (\delta_x, \delta_y, \delta_z), \qquad \delta_\alpha \sim \mathcal{N}(0, \sigma^2) \ (\alpha = x, y, z), \tag{6}$$

and assigns a new atomic coordinate $\boldsymbol{r}_{\mathrm{eq}} + \delta \boldsymbol{r}$ instead of the original lattice position $\boldsymbol{r}_{\mathrm{eq}}$. Note that the global Debye temperature does not describe the local heating inside the cascade, i.e., the thermal spike. In the BCA model, the thermal spike is intrinsically characterized by the collective behaviors of high-energy moving projectiles in the cascade core.

### *2.2.2. Solving collision*

For each active atom, once the candidate targets have been identified by the search procedure, ASIM evaluates nuclear collisions. When several targets simultaneously satisfy the geometric criterion (Eqs. 1-4), the many-body interaction is reduced to a set of effective two-body collisions between the projectile and each target atom, which are described by BCA. In literature, plenty of reports have discussed BCA in detail [42,45,50,51,53]. Here, we give a brief introduction to the calculation of energy loss by elastic nuclear stopping and inelastic electronic stopping. For a collision with an impact parameter $p$, the energy transfer as well as the velocity directions of projectile and target are calculated based on the barycentric scattering angle $\theta$ obtained from the standard scattering integral in the center-of-mass frame, i.e.,

$$\theta(E_r, p) = \pi - \int_{r_0}^{\infty} \frac{2p}{r^2 \sqrt{1 - \frac{V(r)}{E_r} - \frac{p^2}{r^2}}} \mathrm{d}r\,, \tag{7}$$

where $E_r$ is the relative kinetic energy in the center-of-mass frame, and $r_0$ is the closest distance $r$ between projectile and target, satisfying $1/\sqrt{1 - \frac{V(r)}{E_r} - \frac{p^2}{r^2}} = 0$. Here, $V(r)$ is the central screened Coulomb potential, taken as the Ziegler–Biersack–Littmark (ZBL) universal potential [54].

Note that direct numerical evaluation of this integral for every collision would be prohibitively time-consuming, hence ASIM adopts a pre-tabulation strategy: Before a simulation starts, $\theta(E_r, p)$ is computed on a two-dimensional grid spanned by $\log E_r$ and $\log p$, and the resulting values are stored in lookup tables. During irradiation, the required scattering angle $\theta$ for a given $(E_r, p)$ pair is obtained by cubic interpolation on this grid. Furthermore, as the $\theta(E_r, p)$ function depends only on the projectile-target species pair, these tables are written to plain text and can be reused in subsequent runs with the same species, eliminating the need for repeated pre-computation and significantly improving the overall execution efficiency.

In addition to nuclear collisions, inelastic electronic stopping also contributes to the energy change of the projectiles and recoils. Following previous works [45,55], a semiempirical approach combining Oen–Robinson model [56] and Lindhard–Scharff model [57] is employed to describe the electronic stopping. The electronic energy loss $Q$ associated with a collision is decomposed into local and non-local contributions, i.e.,

$$Q = Q^{\mathrm{loc}} + Q^{\mathrm{nl}}. \tag{8}$$

The local term $Q^{\text{loc}}$ is determined by instantaneous collision conditions, whereas the non-local term $Q^{\text{nl}}$ accounts for continuous electronic stopping along the transport path prior to the collision, and is evaluated from the free-flight path length of the projectile between two successive collisions. Therefore, the incident energy $E_0^{(n)}$ for the $n$-th collision is taken as the projectile energy $\mathcal{E}_{\text{p}}^{(n-1)}$ right after the $(n-1)$-th collision, reduced by the non-local electronic loss $Q^{\text{nl},(n)}$ accumulated along the preceding free flight, i.e.,

$$E_0^{(n)} = \mathcal{E}_{\text{p}}^{(n-1)} - Q^{\text{nl},(n)}. \tag{9}$$

In the electronic stopping model used in previous studies [45,55], two empirical parameters $\alpha$ and $\beta$ involved in $Q^{\text{nl}}$ are introduced and calibrated against experimental data. In ASIM, the same parameter values are adopted. Although the non-local electronic energy loss in principle depends on the instantaneous projectile energy along the free path, this model assumes that the projectile energy remain constant as $\mathcal{E}_{\text{p}}^{(n-1)}$, thus makes $Q^{\text{nl},(n)}$ a linear function of the free-path length [55], so that the non-local electronic energy loss is incorporated in a discrete way.

After each collision within the simultaneous collision is solved, ASIM follows a scaling strategy to redistribute the transferred energy and the local electronic loss among the target atoms, following the available reports [45,58]. Specifically, for a projectile interacting simultaneously with $N_{\text{t}}$ target atoms, the scaling factor $\eta$ is defined as,

$$\eta = \frac{N_{\text{t}} E_0}{N_{\text{t}} E_0 + (N_{\text{t}} - 1) \sum_{i=1}^{N_{\text{t}}} E_{\text{t},i}}, \tag{10}$$

where $E_{\text{t},i}$ is the acquired energy of the $i$-th target in the single collision. Then, the corrected target energy $\mathcal{E}_{\text{t},i}$ and local electronic loss $\mathcal{Q}_i^{\text{loc}}$ are reduced to,

$$\mathcal{E}_{\text{t},i} = \eta E_{\text{t},i}, \qquad \mathcal{Q}_i^{\text{loc}} = \eta Q_i^{\text{loc}}, \tag{11}$$

while the target scattering angles keep unchanged. According to the energy and momentum conservation, the projectile’s energy $\mathcal{E}_{\mathrm{p}}$ after collision is given by,

$$\mathcal{E}_{\mathrm{p}} = E_0 - \sum_{i=1}^{N_{\mathrm{t}}} \left(\mathcal{E}_{\mathrm{t},i} + \mathcal{Q}_i^{\mathrm{loc}}\right), \tag{12}$$

and the projectile momentum $\Omega_{\mathrm{p}}$, which is used to determine the projectile’s scattering angle, is approximated as,

$$\Omega_{\mathrm{p}} = \sqrt{2m_{\mathrm{p}}E_0} - \sum_{i=1}^{N_{\mathrm{t}}} \sqrt{2m_{\mathrm{t},i}\mathcal{E}_{\mathrm{t},i}}, \tag{13}$$

where $m_{\mathrm{p}}$ and $m_{\mathrm{t},i}$ denote the atomic masses of the projectile and the $i$-th target, respectively.

### *2.2.3. Displacement and stopping*

When the energy $\mathcal{E}_{\mathrm{t},i}$ transferred to a target atom exceeds its displacement threshold $E_{\mathrm{d}}$, the atom is regarded as displaced from its lattice position and is promoted to an active atom. In this case, the original lattice site is marked as a vacancy. The displaced atom is inserted into the active-particle list with a kinetic energy of $\mathcal{E}_{\mathrm{t},i} - E_{\mathrm{b}}$, where $E_{\mathrm{b}}$ denotes the binding energy of the atom.

Within ASIM, three schemes for assigning $E_{\mathrm{d}}$ are supported: (1) Uniform species-wise thresholds. A conventional mode in which each chemical element is assigned by a single displacement threshold value, identical for all sites of that species in the material. (2) Environment-dependent thresholds. In this mode, $E_{\mathrm{d}}$ depends on the local defect configuration, and the user may provide a table that maps different defect environments to corresponding displacement thresholds. This is particularly important for accurately predicting pore size and edge morphology in irradiated 2D materials [59,60]. (3) User-defined Julia functions. This is the most general mode, where $E_{\mathrm{d}}$ is evaluated by a user-supplied Julia function that can depend on the atomic position, recoil direction, local defect environment, and any other descriptors. This allows highly customized displacement criteria without modifying the central solver. As an example, here we show a user-defined displacement threshold function for a CNT. The displacement threshold depends on the direction of the recoil: For atoms displaced outward (away from the tube axis) and inward (towards the tube axis), the displacement threshold $E_{\mathrm{d}}$ is set to 14.0 and 25.0 eV, respectively [61]. This directional dependence is implemented by only a few lines of Julia code in the input file as,

```julia
DTEMode = 3   # custom displacement-threshold mode
function GetDTECustom(atom::Atom, simulator::Simulator)
  center = [13.9144, 13.91445]
  r = atom.coordinate[2:3] .- center
  v = atom.velocityDirection[2:3]
  if dot(r, v) > 0
    return 14.0
  else
    return 25.0
  end
end
```

After each collision, the kinetic energy of the active atom is updated by subtracting the energy losses due to nuclear stopping and electronic stopping. If its kinetic energy falls below a user-defined transport threshold, the atom is stopped inside the material and removed from the active-particle list. At this point, the neighborhood of the stopped atom is searched for vacancies within a prescribed capture radius. If one or more vacancies are found, the closest vacancy is filled by this atom, and the vacancy is removed from the vacancy list. Meanwhile, the atom is reassigned as a lattice atom at the corresponding site. In addition, when an active atom passes by a vacancy, if its kinetic energy is below the binding energy associated with that vacancy configuration, it will be captured even if the transport threshold has not yet been reached.

## ***2.3. Computational performance***

To evaluate the computational performance, we perform comparisons of the CPU time and resident set size (RSS, memory usage) between ASIM and classical MD for both 2D and 3D systems. As representative cases, the 2D system involves He irradiation of four-layer AB-stacked graphene at an incident energy of 100 eV under normal incidence. To probe the scaling with system size, the four-layer structures are used with three different lateral sizes, corresponding to 800, 51,200 and 1,180,800 atoms. The 3D system involves B implantation into Si(100), with incident energies of 100 eV, 10 keV and 1 MeV.

All timings are measured on a single core of an Intel Xeon Platinum 8358 CPU (2.60 GHz), and the classical MD simulations are run with LAMMPS [62] in serial mode on the same hardware, so that the two codes are compared on an equal footing. For ASIM, the 2D and 3D systems are simulated with static loading mode and dynamic loading mode respectively. For MD, the carbon interaction is described by the LCBOP potential [63] and the Si–Si interaction in the 3D Si system is described by the Tersoff potential [64]. The interaction of incident ion with target (i.e., He–C and B–Si) is described by the ZBL potential [54]. An adaptive timestep is used to ensure that atom moves at most 0.05 Å in a single step. The cascade is considered complete once the maximum atomic speed in the system is reduced below 40 Å/ps. For 3D irradiation using MD, the simulation of 100 eV is conducted with the same box size as ASIM. For 10 keV and 1 MeV, full MD runs would require about ten million and one billion atoms respectively, which are essentially impractical, so the CPU time of MD is not included for the two cases, and only the memory usage is estimated.

Table 1 shows the main results on the comparison of computational cost. In terms of CPU time, ASIM reduces the cost per incidence significantly. In particular, the ASIM time per incidence is in the microsecond to millisecond range, compared to seconds to hours for MD. This corresponds to a speed-up of ~7 orders of magnitude. In terms of memory, ASIM has a larger fixed overhead and therefore uses more memory than MD for very small systems. However, its memory grows more slowly with the number of atoms, so it uses less memory than MD for large systems. Most importantly, owing to the dynamic loading mode, ASIM can treat a realistically sized 3D target of about $10^9$ atoms with only 5.48 GB of memory, whereas a full MD run of the same system is estimated to require about 500 GB.

**Table 1** Comparisons on the computational cost of ASIM and MD for representative 2D and 3D systems, i.e., He irradiation of four-layer AB-stacked graphene and B implantation into Si(100).

| | | CPU time per incidence | | RSS (GB) | |
| --- | --- | --- | --- | --- | --- |
| $E_i$ | $N_{atom}$ | MD | ASIM | MD | ASIM |
| 2D system | | | | | |
| 100 eV | 800 | 55.24 s | 7.83 μs | 0.05 | 0.46 |
| 100 eV | 51,200 | 33.95 min | 191.25 μs | 0.43 | 0.61 |
| 100 eV | 1,180,800 | 11.23 h | 5.72 ms | 8.10 | 2.87 |
| 3D system | | | | | |
| 100 eV | 13,824 | 4.02 min | 0.19 ms | 0.05 | 0.45 |
| 10 keV | 15,266,024 | - | 10.14 ms | 7.59 | 0.82 |
| 1 MeV | $\sim 10^9$ | - | 207.23 ms | ~500 | 5.48 |

In literature, it was shown that MARLOWE can simulate about one incidence for 5 keV H implantation into W in about 23 ms on a single core [65], whereas ASIM completes the same case in ~3 ms, suggesting higher efficiency of ASIM compared to MARLOWE. These comparisons and analyses demonstrate the high performance of ASIM in simulating ion irradiation of materials with different dimensionalities.

# 3. Examples and verification

To assess the accuracy of ASIM, we apply the framework to target materials of different dimensionalities under various irradiation conditions. As the prototypical probe, we first examine the ion implantation of crystalline Si, comparing the obtained ion range profiles against available experimental data. Then, the irradiation of low-dimensional targets is investigated, including free-standing and supported graphene, *h*-BN, CNT, and $C_{60}$ fullerene (see Section 4 in the Supplementary Material). Benchmark sputtering yields and defect statistics against reference MD simulations are explored in detail. Throughout these simulations, only the input files are varied while the internal code remains unchanged, so that the comparisons can justify the intrinsic predictive capability within an integrated framework across bulk and low-dimensional material systems.

## ***3.1. Ion implantation of 3D Si***

To verify the validity of ASIM on 3D target systems, we consider the ion implantation into crystalline Si(100), which is a key process in fabricating semiconductor devices and a standard benchmark for BCA-based implantation simulators [51,55,66,67]. The Si(100) target includes a 0.5 nm amorphous surface layer to represent the surface disorder of HF-etched silicon, with lattice vibrations at 300 K, a Gaussian beam divergence of 0.5° around the nominal incidence direction, and a collision search cut-off of $p_{\text{max}}$ = 1.8 Å (see Fig. 3(a)). Due to the large scale of the target system (~ μm), dynamic loading mode is employed. For each ion incidence, the impact position (the ion’s initial x-y coordinates) is sampled from a uniform distribution across the whole surface. The displacement threshold energy $E_{\text{d}}$ of Si atom is 20.0 eV, as reported in previous studies [68].

We first examine the concentrations of implanted boron (B) and the depth $R_{\text{p}}$ distributions for normal-incidence implantation over a wide range of incident energies. The depth profiles are compared with available experimental reports, with $E_{\text{i}}$ of 0.5 keV [67], 2.0 keV [69], 10.0 keV [70], 15.0 keV [67], 80.0 keV [71], 1.7 MeV [55] and 2.9 MeV [55]. As shown in Fig. 3(b), at a low incident energy of 0.5 keV, a sharp peak of B concentration near the surface is clearly observed. With increasing energies, the concentration becomes progressively broadened with $R_p$ and develops long tails towards the bulk, such as the case of 80.0 keV. For MeV implants as shown in Fig. 3(c), the projected range is extended to micrometer-scale depth. Meanwhile, the near-surface concentration is strongly suppressed and almost no dose remains at shallow depths. Considering that channeling is expected to be pronounced under $0°$ incidence (see supplementary videos V1 and V2), the excellent agreement between the simulated results and the experimental SIMS measurements across both shallow and deep regions demonstrates that ASIM provides a highly accurate description of ion transport in crystalline Si.

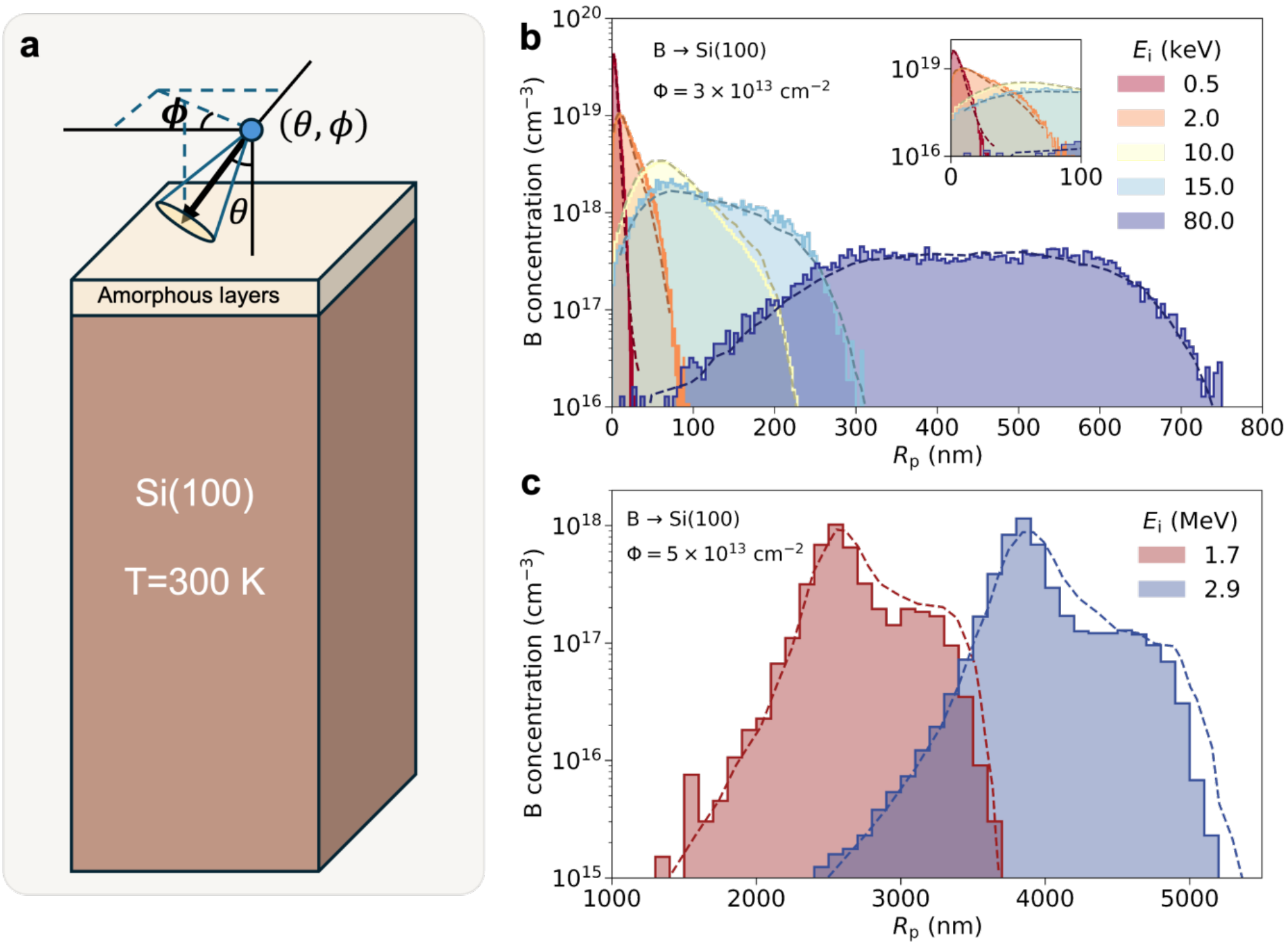

**Fig. 3.** Implantation of B in crystalline Si(100). (a) Schematic of the irradiation system. $\theta$ and $\phi$ denote the tilt and rotation angles of incident direction with respect to the surface normal direction, respectively. (b) Profiles of B concentrations against depth $R_p$ with keV implants ($E_i$ = 0.5, 2.0, 10.0, 15.0 and 80.0 keV). Inset magnifies the near-surface region ($R_p < 100$ nm) to highlight the shallow part of profiles. The experimental fluences $\Phi$, differing for each $E_i$, are all scaled to $3 \times 10^{13}$ $cm^{-2}$ for clarity. (c) Profiles of B concentrations against depth $R_p$ with MeV implants ($E_i$ = 1.7 and 2.9 MeV). In (b) and (c), histograms show ASIM simulated results, and dashed curves represent the experimental SIMS measurements [55,67,69–71].

We also consider different tilt angles $\theta$ and ion fluences $\Phi$ to validate the channeling response and dynamic target evolution. Fig. 4(a) shows the angular dependence for B implantation into Si(100) at $E_i$ = 10 keV and a fixed fluence $\Phi = 5 \times 10^{14}$ $cm^{-2}$. As the tilt angle increases from 0° to 10°, the simulated distributions shift to shallower depths and become narrower, consistent with the progressive suppression of channeling. Importantly, we can see that the ASIM simulated curves follow closely the experimental SIMS profiles [70] for each angle. We further consider the case of an amorphous Si target, which is obtained by maximally randomizing atomic positions to remove lattice order. Clearly, the channeling tail disappears, and the resulting depth distribution also matches the experimentally measured profile well [70].

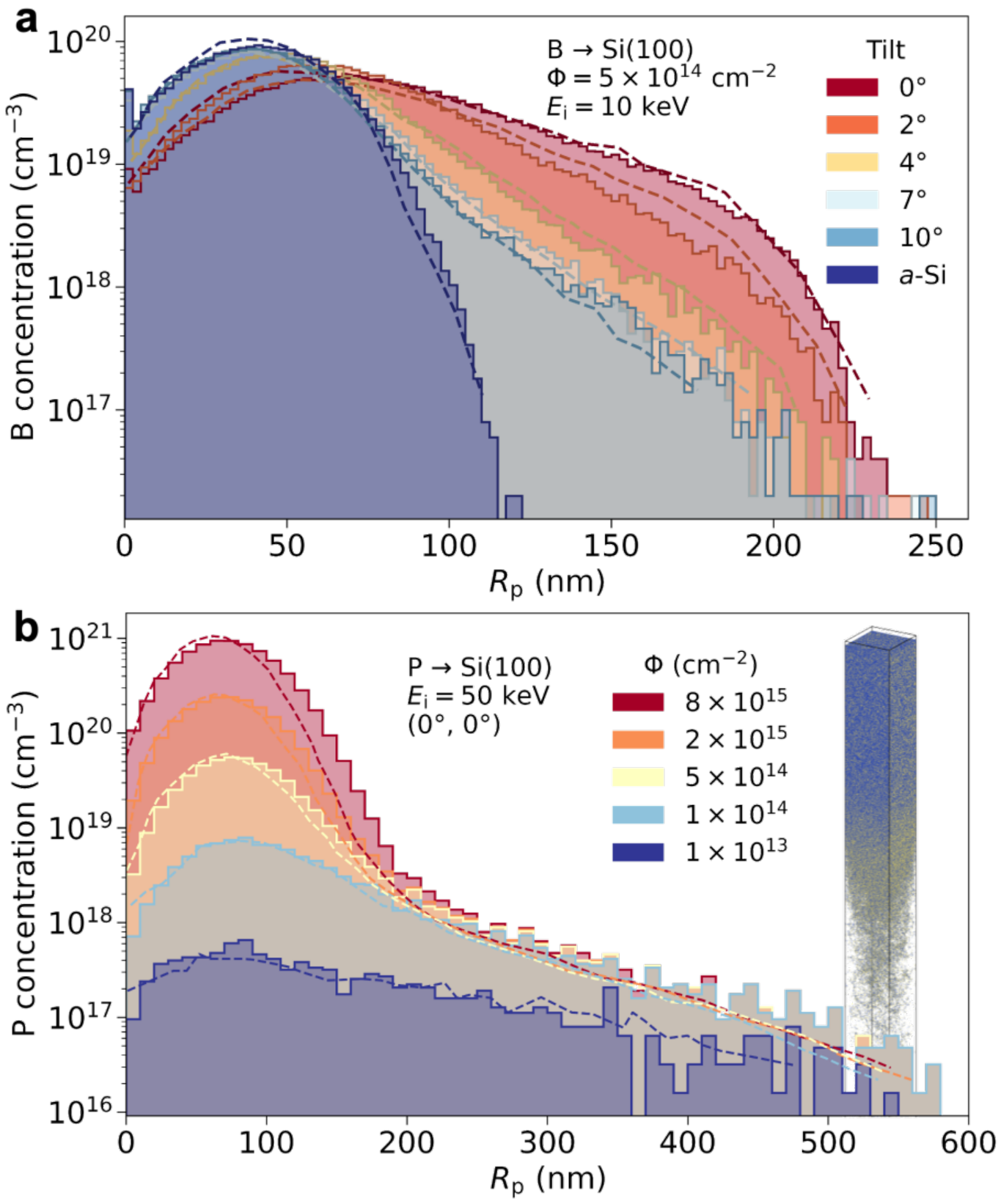

**Fig. 4.** Profiles of B and P implantation in crystalline Si(100) with different tilt angles and fluences. (a) B concentrations against depth $R_p$ with $\Phi = 5 \times 10^{14}$ $cm^{-2}$ and $E_i$ = 10 keV for different tilt angles (0°, 2°, 4°, 7°, 10°) with a rotation angle of 30° and for an amorphous Si target (*a*-Si). (b) P concentrations against depth $R_p$ with $E_i$ = 50 keV and a normal incidence (0°, 0°) for fluence $\Phi$ ranging from $1 \times 10^{13}$ to $8 \times 10^{15}$ $cm^{-2}$. Inset on the right shows the simulated spatial distribution of irradiation generated defects for $\Phi = 8 \times 10^{15}$ $cm^{-2}$, where grey dots denote self-interstitials and blue dots denote vacancies. In (a) and (b), dashed curves represent the experimental SIMS measurements [70,72].

Figure 4(b) presents the normal-incidence implantation of phosphorus (P) into Si(100) at $E_i$ = 50 keV for a series of fluences in comparison with the experimental data [72]. As the fluence increases from $1 \times 10^{13}$ to $8 \times 10^{15}$ $cm^{-2}$, the depth distributions do not simply scale in amplitude: The shallow part of the profile grows and becomes broader, whereas the deep tail is progressively suppressed. This behavior reflects the production of defects and the associated increase of amorphization, which hinder further penetration of the incident ions into the bulk. Remarkably, we can see that ASIM reproduces these non-linear changes very well, suggesting that the implemented defect-accumulation and structure-update schemes correctly capture how implantation-induced damage feeds back on subsequent ion transport. The excellent agreement between ASIM and SIMS data for both B and P implantation demonstrates that the description of irradiation response remains valid across different dopant species. These results show that ASIM correctly captures both the angular- and fluence-dependent target evolution on channeling in crystalline Si, and can describe well the ion irradiation behaviors of amorphous materials.

### *3.2. Ion irradiation on 2D structures*

To assess the performance of ASIM for low-dimensional targets, we next consider ion irradiation on 2D graphene and *h*-BN. The predictive accuracy for noble-gas irradiation on free-standing 2D materials is evaluated by comparing ASIM and MD simulations for monolayer graphene (see details in supplementary Fig. S1). Beyond this baseline capability, we also demonstrate the performance of ASIM in more complex target conditions, including substrate-supported graphene and defect-containing *h*-BN.

The structural models of free-standing and Au(111)-supported graphene are shown in Figs. 5(a) and (b), respectively. The ASIM simulated results on noble-gas irradiation are compared with MD results [34]. In these simulations, the incident ion direction is along the surface normal and incidences are repeated for 10000 times with random impact position for each $E_i$. $E_d$ of C is set to 22.0 eV [73], while $E_d$ for Au is set to 25.0 eV [74].

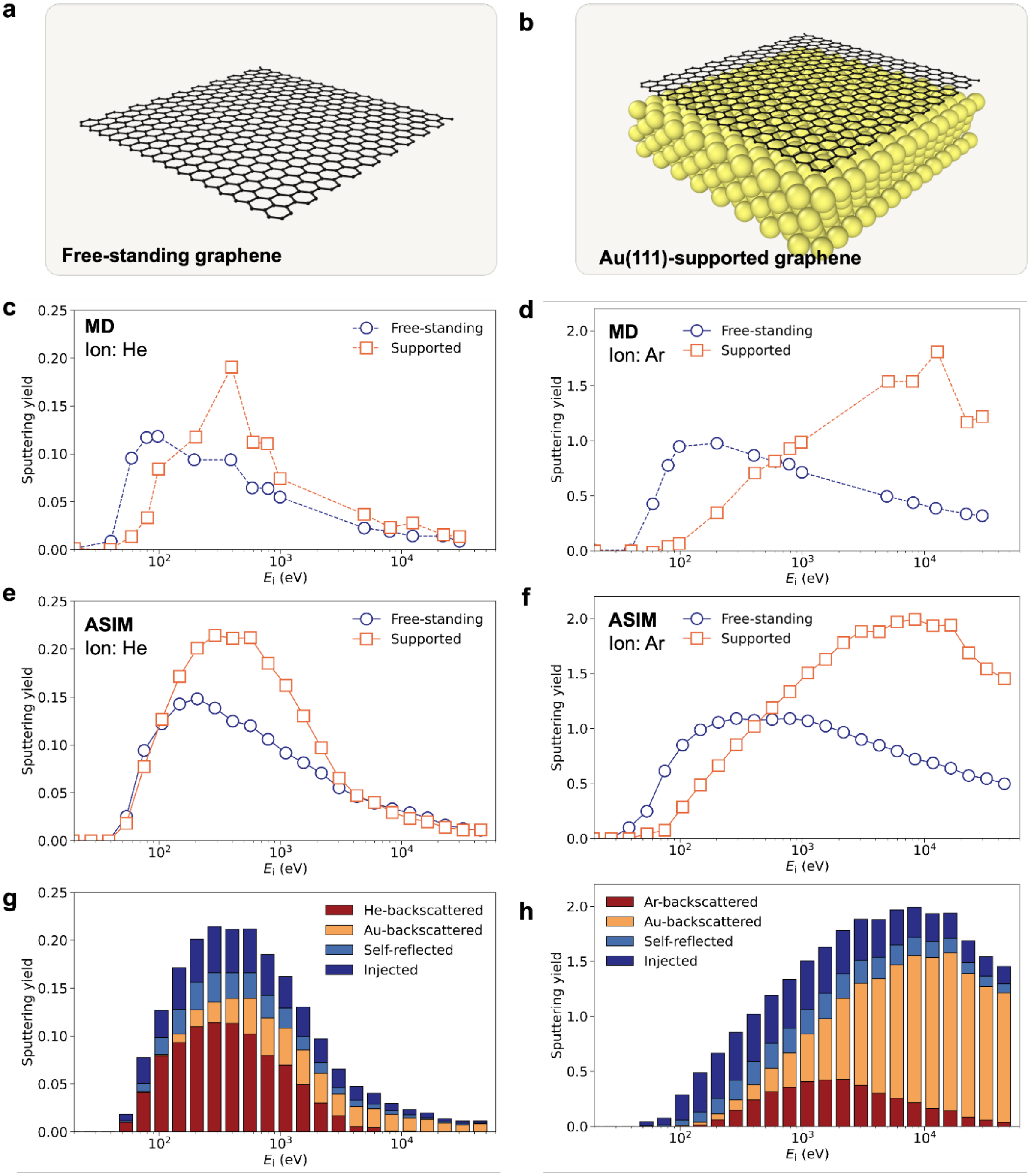

**Fig. 5.** Response behaviors of free-standing and Au(111)-supported graphene under He/Ar irradiation. (a,b) Schematics of free-standing and Au(111)-supported graphene. The simulation models are infinite along horizontal directions by setting periodic boundary conditions in x and y directions. (c,d) MD simulated C atom sputtering yields as functions of $E_i$ with the ion species of He and Ar [34]. (e,f) ASIM simulated C atom sputtering yields as functions of $E_i$. (g,h) Decomposition of the total sputtering yields for Au(111)-supported graphene into different contributions.

Figures 5(c-f) present the C atom sputtering yields obtained from ASIM and MD reference data [34] for helium (He) and argon (Ar) irradiation. For both ion species, ASIM can well reproduce the response behaviors obtained by MD: When the graphene is placed on Au(111) substrate, the sputtering peak shifts to higher incident energies and its magnitude is noticeably enhanced compared to the case of free-standing graphene. Strikingly, the absolute values of the sputtering yield between ASIM and MD are in perfect agreement across the whole energy range. As ASIM can efficiently average over a large number of cases, the energy dependence of sputtering yield is much smoother, whereas the MD curves exhibit stronger statistical fluctuations.

Besides the total sputtering yields, ASIM also allows a detailed analysis on the microscopic origin of sputtered C atoms, particularly important for irradiation on the supported system. Specifically, the total sputtering yield of C atoms in Au(111)-supported graphene can be decomposed into four major contributions [30,34]: (1) Ion-backscattered, where the incident ion that collides on Au is reflected back and then knocks out a C atom, (2) Au-backscattered, where Au atoms that are set in motion by the collision cascade recoil into graphene and displace C atoms, (3) self-reflected, where a C atom is first knocked onto Au surface and subsequently reflected back, and (4) injected, where a C atom is directly driven into the Au bulk. For He irradiation (see Fig. 5(g)), the high-energy enhancement of sputtering is dominated by the ion-backscattered mechanism, i.e., light He ions readily reverse their direction on the substrate after they penetrate graphene, and have an additional chance to displace C atoms. In contrast, for the heavier ion Ar (see Fig. 5(h)), the substrate Au lattice could be strongly disturbed, and at high energies the Au-backscattered recoils become the main source of C sputtering. Thus, although both He and Ar show enhanced high-energy sputtering when a substrate is present, the underlying mechanisms are drastically different. Importantly, we can notice that ASIM not only reproduces the sputtering probabilities obtained from MD simulations, but also provides smoother statistics and a more transparent decomposition of the physical processes responsible for defect production that greatly benefits understanding the fundamental mechanism, thanks to its high efficiency and explicit recording of structural evolution.

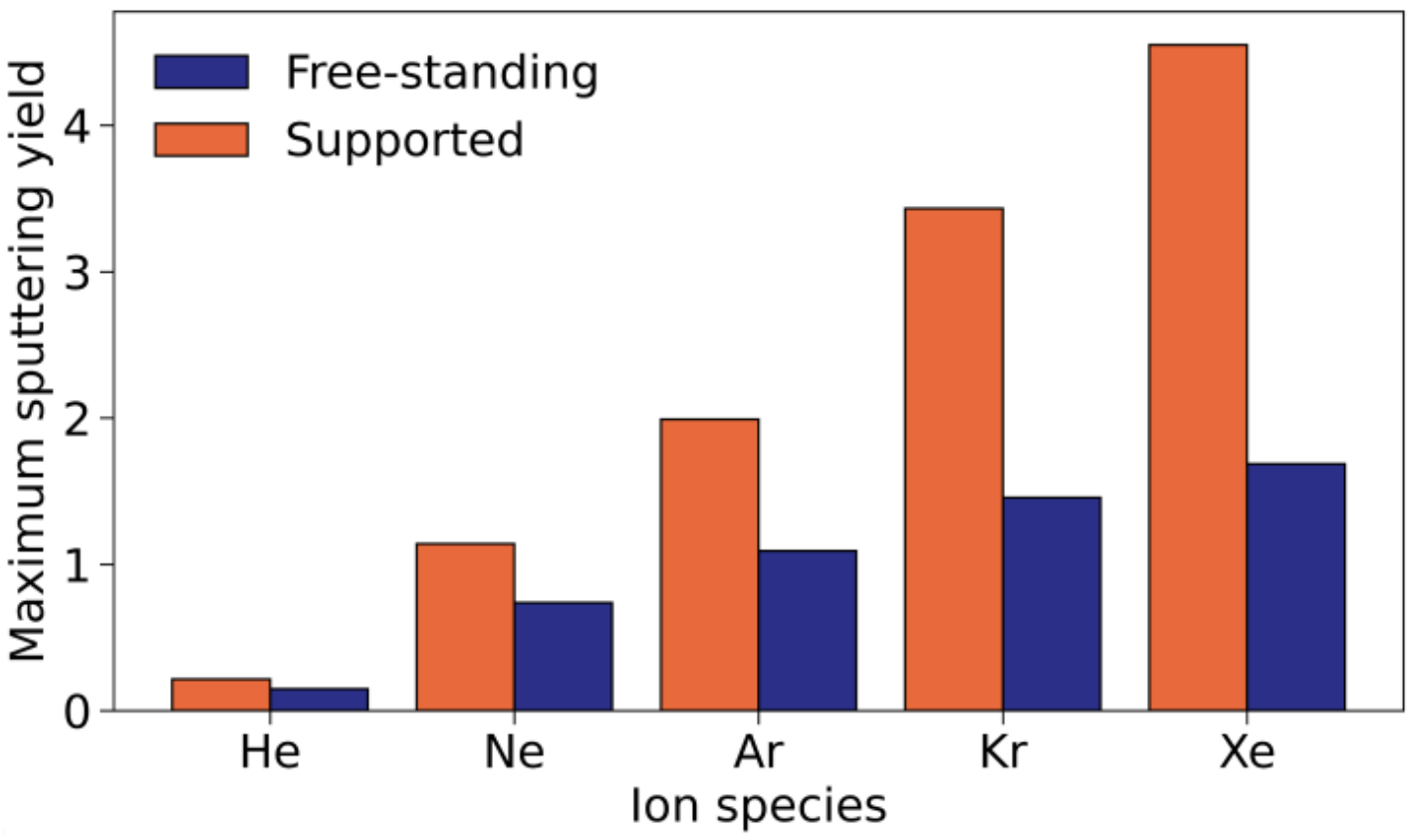

**Fig. 6.** Maximum sputtering yields of C atoms for free-standing and Au-supported graphene under irradiation of different noble-gas ions. The bars show peak values of the sputtering yield versus incident energy for each ion species (He, Ne, Ar, Kr and Xe).

Benefiting from the high computational efficiency of ASIM, we can easily scan a wider set of ion species and compare the irradiation behaviors. Fig. 6 shows the simulated maximum sputtering yield of C atoms for different incident ion species, including He, Ne, Ar, Kr and Xe. For both free-standing and supported graphene, the maximum sputtering yield increases monotonically with heavier ions from He to Xe (see the detailed values at different $E_{\mathrm{i}}$ in supplementary Fig. S2). Clearly, we can also see that the increase is much faster for the supported system, indicating that substrate-mediated processes become progressively more important for heavier ions. In other words, heavier incident ion will have more pronounced enhancement of sputtering induced by the Au substrate. With the decomposition of sputtering yield as discussed above, the physical origin lies in the fact that heavier ions produce much stronger cascades in the Au substrate, so that Au-backscattered recoils knock out C atoms from graphene more frequently, leading to a larger substrate-induced contribution to the total sputtering yield.

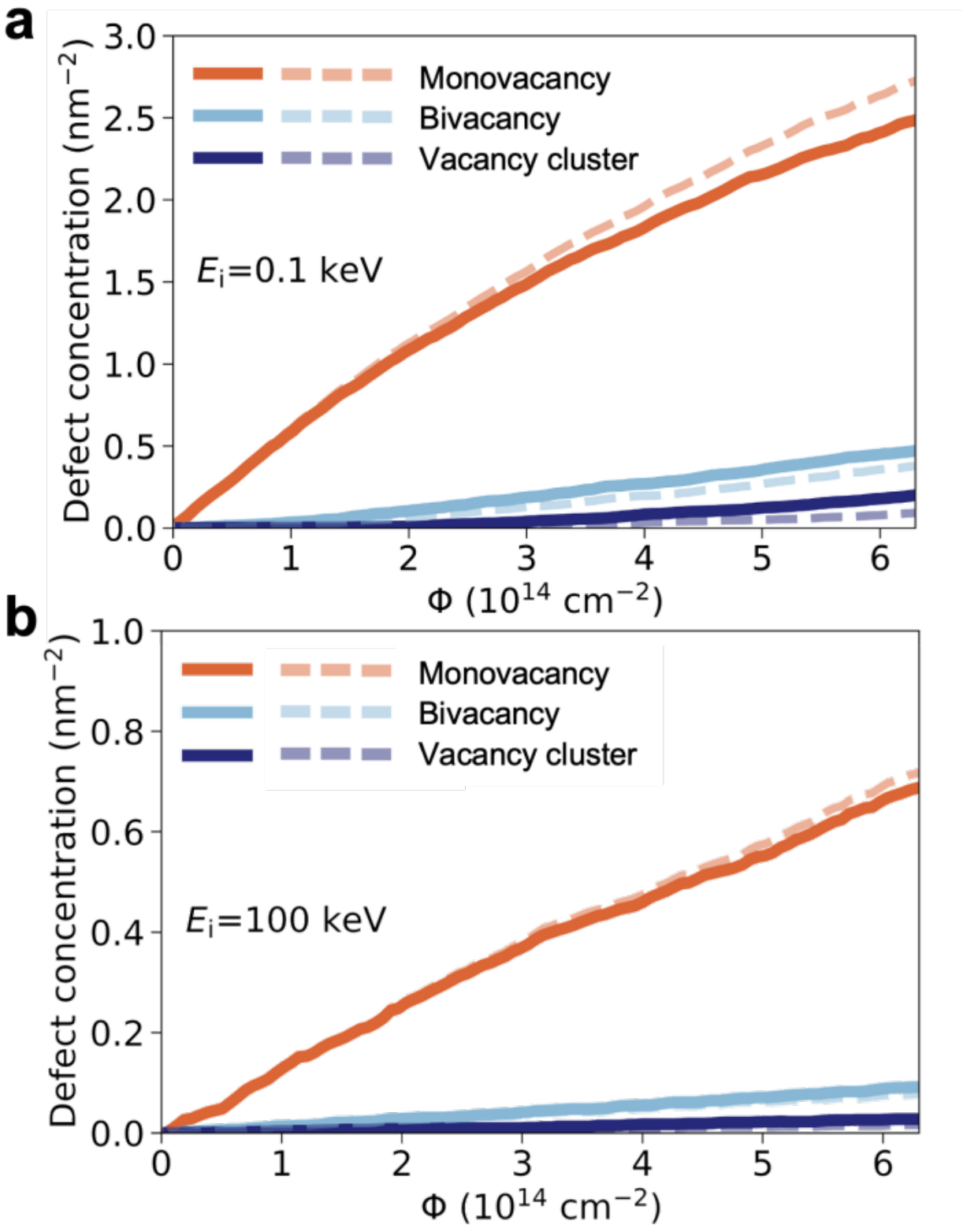

**Fig. 7.** Defect concentration with respect to ion fluence in Ne-irradiated 2D *h*-BN. (a) and (b) show the simulated results with an incident energy $E_i$ of 0.1 and 100 keV, respectively. Solid lines represent simulation results with environment-dependent $E_d$, while dashed lines denote the reference results with a uniform $E_d$ under identical irradiation conditions.

In practice, the existence of structural defects, such as vacancies, may affect the probability of displacing an atom from its lattice site nearby the defect, so the assumption of a constant $E_d$ could lead to inaccurate prediction of irradiation response [59,60]. In this context, the high flexibility of ASIM in allowing environment-dependent $E_d$ assignments can be highly advantageous when a precise defect morphology is required. This is even more significant for ion irradiation with large fluence $\Phi$: As the irradiation proceeds, more defects are introduced, resulting in more lattice atoms with defects nearby, which may exhibit drastically different local environment as compared to the original structure.

To demonstrate the impact of environment-dependent $E_d$, we conduct simulations of neon (Ne) irradiation on 2D *h*-BN under a relatively high fluence of $\Phi = 6.3 \times 10^{14}$ cm$^{-2}$ with $E_d$ to be environment-dependent or constant. For each B or N atom in *h*-BN, there are a total of $2^9$ possible nearby vacancy arrangements within the area including second nearest neighbors. Due to the rotation and inversion symmetries of hexagonal lattice of *h*-BN, 101 configurations (including the original one) are identified as unique. $E_d$ for B and N in each environment is calculated via AIMD simulations as implemented in VASP [75,76] (see details in supplementary Fig. S3) and is set as the input for simulations with environment-dependent $E_d$. For the case of constant $E_d$, the AIMD simulated $E_d$ is 19.8 eV for B and 22.7 eV for N, almost same as the values reported in the previous work [77]. Ion irradiation simulations suggest that under an incident energy of $E_i$ = 100 eV (see Fig. 7(a)), the difference of defect concentration between the scenarios of constant $E_d$ and environment-dependent $E_d$ emerges at $\Phi = 2 \times 10^{14}$ $cm^{-2}$, which further increases with higher $\Phi$. It is also observed that fewer monovacancies and more vacancy clusters are produced for the environment-dependent $E_d$. This is because monovacancies have higher probabilities to grow larger due to the lower $E_d$ for vacancy-nearby atoms. Furthermore, with a larger incident energy of $E_i$ = 100 keV, the difference is not that obvious (see Fig. 7(b)). This could be understood by the fact that with a larger value of $E_i$, the displacement probability tends to be less sensitive to $E_d$.

### ***3.3. Ion irradiation on 1D CNT***

To further demonstrate the capability of ASIM for 1D nanostructures, we consider the irradiation of noble-gas on a (10,10) single-walled CNT (see Fig. 8(a)). Here, Ar atoms are launched with uniformly distributed impact points covering the whole CNT. To account for the strong directional dependence of atomic displacement in a curved geometry, we employ anisotropic displacement threshold energies, with $E_d$ = 14.0 eV for outward displacement and $E_d$ = 25.0 eV for inward displacement [61], as implemented via a user-defined $E_d$ function.

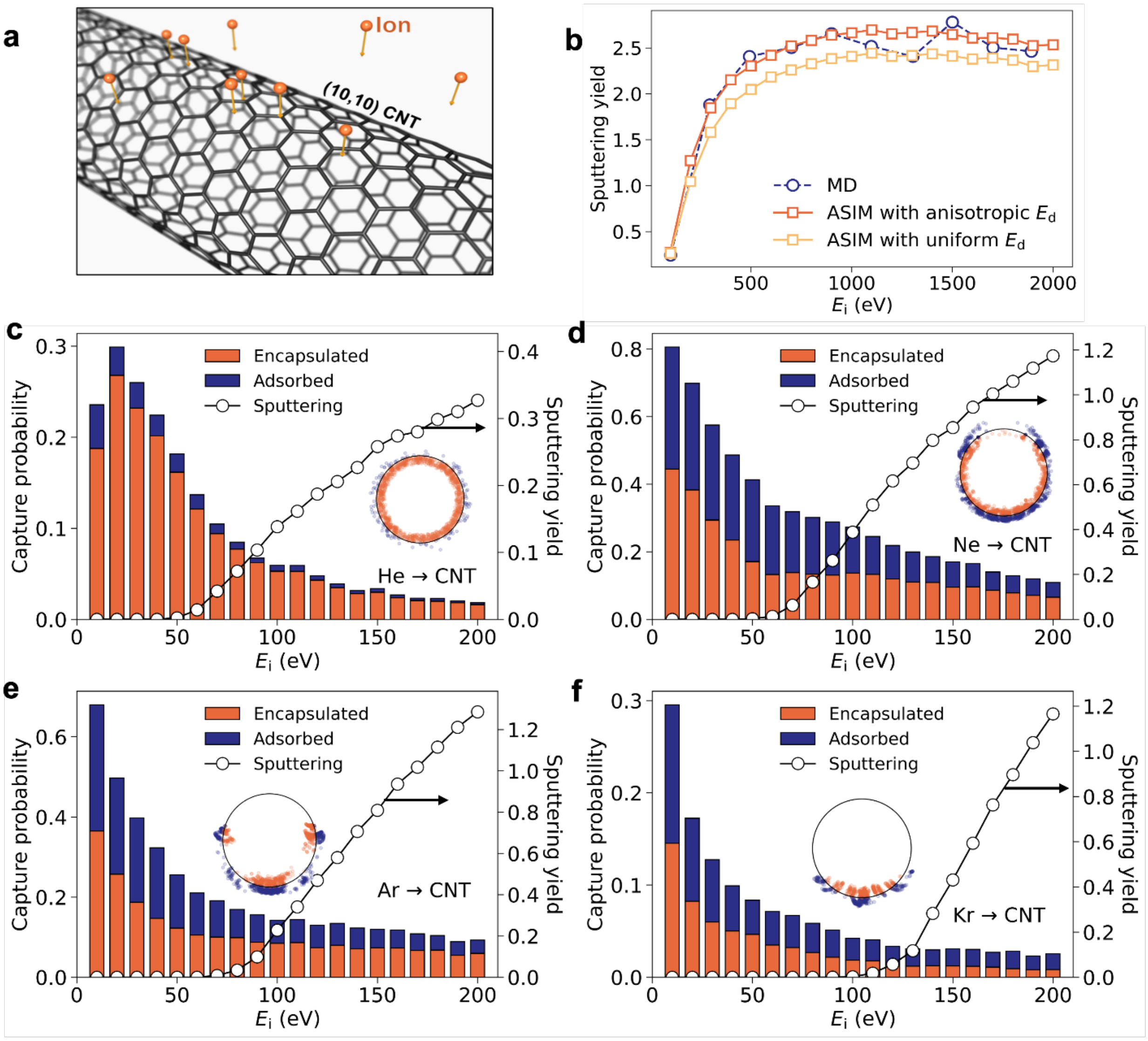

**Fig. 8.** Ion irradiation on 1D CNT. (a) Schematic of noble-gas ions incident into a (10,10) single-walled CNT. Periodic boundary condition is set along the tube axis. (b) Sputtering yield of C atoms as a function of Ar energy $E_i$. MD data are taken from the previous work [78]. (c)–(f) Outcome statistics for He, Ne, Ar and Kr irradiation, respectively. Bars show the probabilities of ions being encapsulated inside the CNT or being adsorbed on the outer wall (left axis), while the black curves with circles give the corresponding C sputtering yields (right axis). Insets illustrate representative cross-sections of ion distributions after irradiation for each ion species, where brown circles represent the encapsulated ions and blue circles denote the adsorbed ions.

Figure 8(b) compares the C sputtering yield as a function of ion energy between MD [78] and ASIM with two $E_d$ modes. When a uniform $E_d$ = 20.0 eV is used, ASIM reproduces only the qualitative trend and systematically underestimates the sputtering yield at intermediate and high energies compared to MD. In contrast, when the anisotropic $E_d$ is applied, the ASIM curve almost coincides with the MD data over the whole energy range, including the peak value and the corresponding $E_i$ position. This demonstrates that, given a realistic direction-dependent $E_d$, the present BCA scheme can reach MD-level accuracy while retaining its much higher computational efficiency.

We also analyze the simulation results of different ions (He, Ne, Ar, Kr) incident on the CNT (see Figs. 8(c)–8(f)). For each species, the outcomes are classified into encapsulated (ions end up inside the CNT) or adsorbed (ions are attached to the outer wall of CNT). Note that, in realistic conditions, the adsorbed noble-gas atoms may be detached from the material due to the weak interaction with the surface of CNT. As $E_\mathrm{i}$ increases, the encapsulated probability generally decreases for all ions, while the sputtering yield generally increases after a critical value of $E_\mathrm{i}$ is reached for each species. This provides a practical non-destructive energy window for achieving ion capture. Within this window, Ne exhibits the highest encapsulation probability among all ion species. This can be attributed to the ions’ atomic masses: For the lighter He ions, they are more prone to large-angle scattering when they encounter C atoms, preventing them entering CNT, while for the heavier ions (Ar and Kr), they tend to traverse CNT due to the averagely less momentum transfer during collision, reducing the probability of being encapsulated in CNT. Besides, it is demonstrated that as the ion atomic number increases, the sputtering threshold shifts to larger $E_\mathrm{i}$. This trend can be generally explained by the two-body BCA energy transfer: In a single two-body collision, an $E_\mathrm{i}$ that allows C atom displacement to occur satisfies, $E_\mathrm{i}/E_\mathrm{d} \geq (m_\mathrm{p} + m_\mathrm{t})^2/(4m_\mathrm{p}m_\mathrm{t})$. For He, Ne, Ar and Kr, the critical ratios of $E_\mathrm{i}/E_\mathrm{d}$ are 1.33, 1.06, 1.41 and 2.28, respectively. Combined with the fact that in the multi-target simultaneous collision, more energy will be transferred to nearby target atoms for heavier ions, it is reasonable that the overall sputtering threshold rises with increasing ion atomic number. These analyses reveal that ASIM not only reproduces the detailed MD benchmarks for CNT sputtering, but also provides practical guidance for experiments by mapping out, for each ion species, the energy ranges where high encapsulation probability can be achieved before significant structural degradation occurs. Such capability will be useful for ion-beam-assisted CNT filling applications, such as in preparing encapsulated non-precious-metal catalysts for durable hydrogen-evolution electrocatalysis [79].

It is noted that apart from the specific BCA displacements (i.e., the displaced atoms and the defects left), ASIM treats the global lattice as rigid and does not model the gradual structural deformation that may occur over long irradiation time, such as the bending of CNTs. Benefiting from its modular design, however, ASIM can be readily coupled with external tools such as LAMMPS to perform irradiation simulations, which would capture such deformation. We believe this deserves for future research.

## Conclusions

In summary, we have developed a BCA-based general framework ASIM for efficiently simulating ion irradiation on multi-dimensional materials. ASIM offers an integrated platform, where users can seamlessly conduct simulations under various irradiation conditions. One key advantage of ASIM lies in its high flexibility, allowing for the implementation of user-programmable rules such as environment-dependent and anisotropic displacement thresholds $E_{\mathrm{d}}$, which is crucial for accurately predicting defect morphologies and yields in nanostructures. The high reliability of ASIM is validated by simulations of ion implantation in bulk Si, as well as the irradiation on different low-dimensional nanomaterials, including graphene, *h*-BN, CNT and fullerene, showing excellent agreement with experimental data and MD results. These features make ASIM particularly attractive for determining the irradiation conditions for desired material properties, such as in chemical doping, nanopore fabrication and atom encapsulation. Moreover, thanks to its modular design and Julia-based implementation, ASIM is highly extensible, generally applicable to different material systems and device components. External modules, such as kinetic Monte Carlo and machine-learning models, can be readily coupled to ASIM, highlighting the significant potential for addressing more complex irradiation mechanisms and scenarios.

# Declaration of competing interest

The authors declare that they have no known competing financial interests or personal relationships that could have appeared to influence the work reported in this paper.

# Acknowledgements

This work is supported by the Fundamental Research Funds for Central Universities, the National Key R&D Program of China (Grant No. 2022YFF0708800), the Natural Science Foundation of Zhejiang Province (Grant No. LZ22A040004), the National Natural Science Foundation of China (Grant No. 11674042), and the Research Funding of Hangzhou International Innovation Institute of Beihang University (Grant No. 2024KQ003). We also acknowledge the support from the Center for High-Performance Computing of Beihang University (BHHPC) and the High-Performance Supercomputing Center of Hangzhou International Innovation Institute, Beihang University.

# Data availability

Data will be made available on request.

# Supplementary materials

Supplementary material associated with this article can be found.

Supplementary Material for

# ASIM: An atomic-scale simulation framework for ion irradiation on multi-dimensional materials

Ke Xu[a], Wenjin Gao[a,b], Guang-Hong Lu[b], Miao Zhou[a,b,c,*]

[a] *Hangzhou International Innovation Institute, Beihang University, Hangzhou 311115, China*
[b] *School of Physics, Beihang University, Beijing 100191, China*
[c] *Tianmushan Laboratory, Beihang University, Hangzhou 311115, China*

[*]Corresponding author.
E-mail address: mzhou@buaa.edu.cn

# Section 1. Defect yields for ion irradiation on free-standing graphene

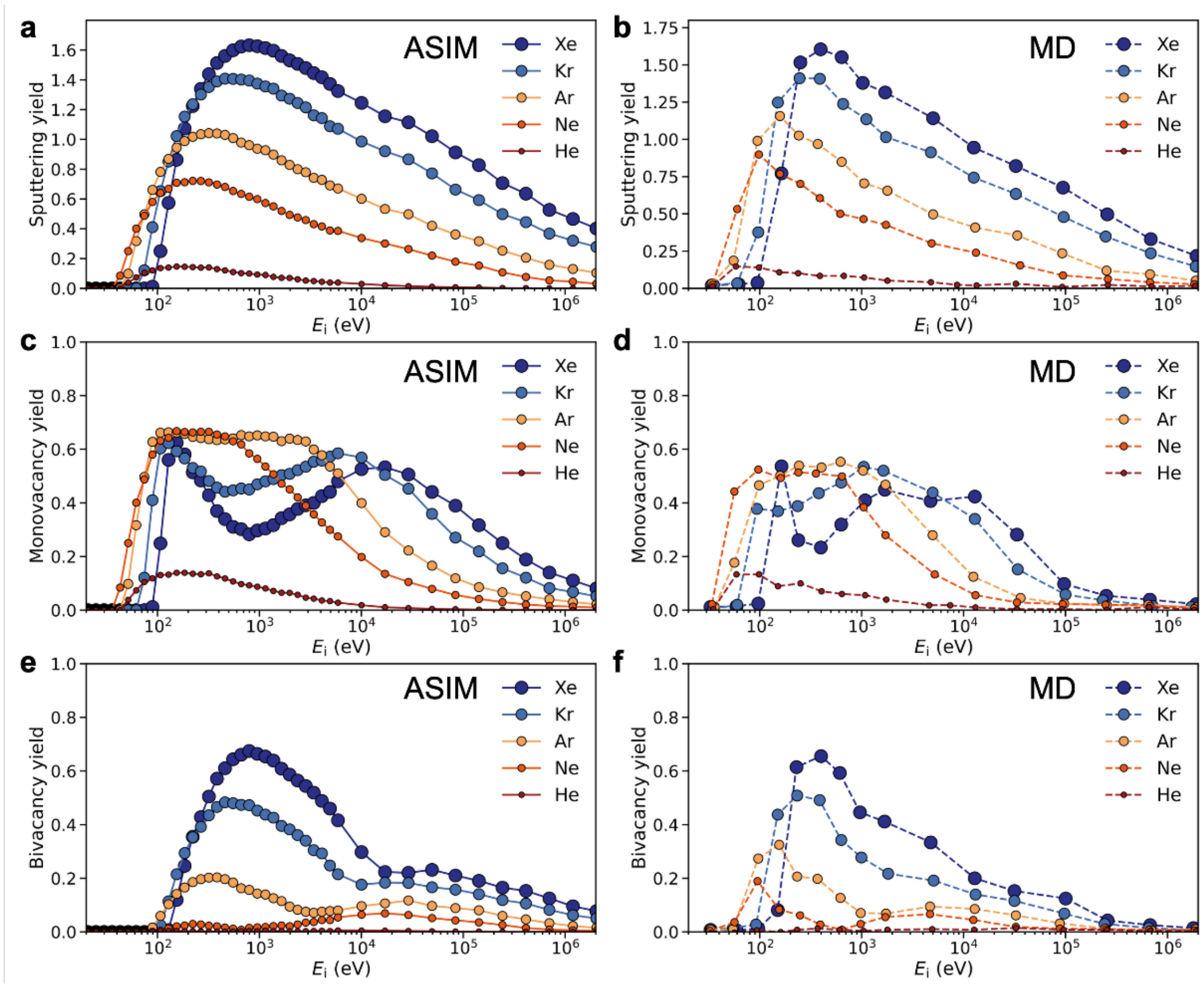

**Fig. S1.** Comparison of the defect yield for noble-gas irradiation on free-standing graphene between ASIM and MD. (a,b) Sputtering yield, (c,d) monovacancy yield, and (e,f) bivacancy yield. The MD data are taken from the previous reference [1].

To validate the basic performance of ASIM on 2D materials, simulations of ion irradiation on free-standing graphene are conducted, and the results are compared with those of the previous work [1]. In all simulations, the noble-gas ion (He, Ne, Ar, Kr and Xe) has an incident direction perpendicular to the graphene sheet. For each $E_i$, independent incident simulations are repeated 10000 times with random impact positions. Then, sputtering yield, monovacancy yield and bivacancy yield are calculated via dividing the total number of sputtered C atoms or corresponding defects by the repeated times. Clearly, the results show that ASIM agrees well with MD not only in the overall trend but also quantitatively (Fig. S1). It is worth mentioning that for heavier ion species like Xe and Kr, a valley appears between the two peaks of monovacancy yield in the energy range of 200 eV ~ 10 keV. This is caused by the increase of bivacancy generation, and is well reproduced by ASIM. Benefiting from the high computational efficiency of the BCA based collision solver, ASIM can readily simulate a relatively large number of repeated cases, leading to smoother statistical curves than those obtained from MD.

We also note that the same cases have been conducted by I2DM [2], demonstrating a comparable accuracy with ASIM. However, ASIM consumes only ~1% of the computational time required by I2DM.

## Section 2. Different noble-gas ion irradiation on free-standing and supported graphene

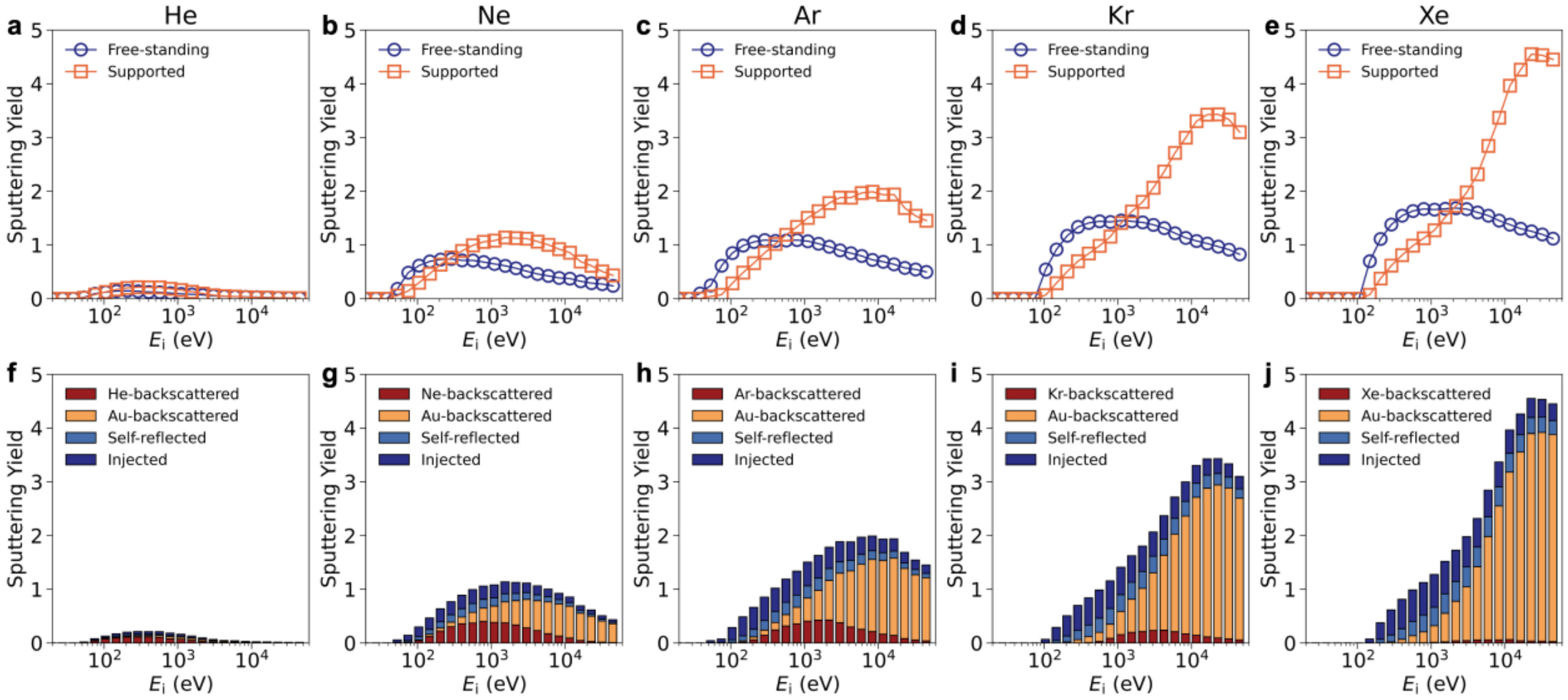

**Fig. S2.** Irradiation on free-standing and Au(111)-supported graphene by different noble-gas ions. (a)-(e) Total sputtering yields as a function of $E_i$ from He to Xe. (f)-(j) Decomposition of the sputtering yields for the Au(111)-supported system into different sputtering mechanisms as a function of $E_i$.

We have simulated He, Ne, Ar, Kr and Xe irradiation on free-standing and Au(111) supported graphene. Fig. S2 summarizes the sputtering yields as a function of $E_i$, together with the relative contributions of different sputtering mechanisms for the supported system. All ion species present a similar trend, where the sputtering yields of the supported system have higher peak values and the larger corresponding $E_i$ than those for free-standing graphene, but the absolute values vary significantly across the species. In general, heavier ions lead to more sputtering for both free-standing and supported systems. The maximum sputtering yields for the supported system increase more rapidly than those for free-standing graphene. This behavior can be attributed to the enhanced backscattering of substrate Au atoms under heavier-ion irradiation.

## Section 3. Environment-dependent displacement threshold energies for *h*-BN

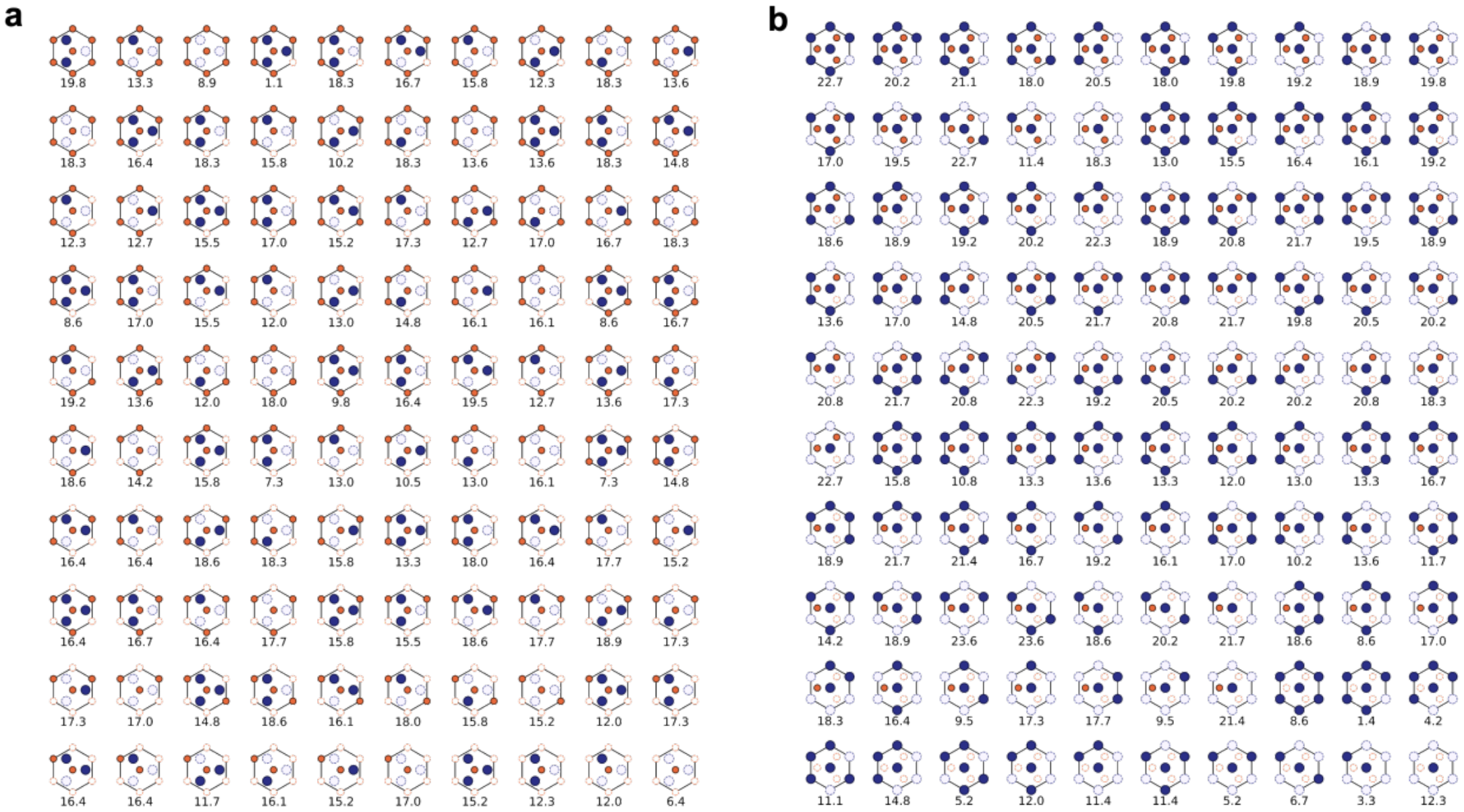

**Fig. S3.** Environment-dependent displacement threshold energies $E_d$ of B and N atoms in 2D *h*-BN. (a,b) Distinct local vacancy arrangements within the area including second nearest neighbors of (a) B atom and (b) N atom, together with the corresponding $E_d$ in eV. Brown and blue circles denote B and N atoms, respectively. Blank circles denote vacancies.

Considering the rotation and inversion symmetries of *h*-BN, for each B or N atom, there are a total of 101 unique nearby vacancy arrangements within the area including second nearest neighbors. Each arrangement is defined as a distinct local environment of the central B or N atom, which in turn yields a specific displacement threshold energy $E_d$. We compute $E_d$ for each environment using AIMD with VASP software [3,4]. For a given environment, the atomistic model is constructed by first introducing the corresponding vacancies. Then, a series of dynamic processes are performed by assigning different initial kinetic energies to the central atom. By observing the resulting trajectories, the minimum kinetic energy that causes the atom permanently displaced away is identified as $E_d$. The configurations (defect environments) and their corresponding $E_d$ are shown in Fig. S3.

## Section 4. Ion irradiation on 0D $C_{60}$ fullerene

To validate ASIM for 0D systems, we perform the ion irradiation on a C60 fullerene and compare the results with MD simulations. As shown in Fig. S4(a), He ions are incident on C60 along a fixed direction, with the impact point sampled uniformly over the projected area of the cage, and the incident energy $E_i$ is varied from 100 to 1000 eV. In MD simulations, the C–C interaction is described by the LCBOP potential [5] and the He–C interaction by the ZBL potential [6]. At each energy, 100 independent impacts are simulated. The displacement of a C atom from the curved cage is anisotropic, so in ASIM a direction-dependent displacement threshold is applied through a user-defined $E_{\mathrm{d}}$ function, i.e., 22.5 eV for outward displacement and 35.0 eV for inward displacement. These threshold energies are obtained with the same LCBOP potential, ensuring a consistent comparison. Benefiting from its high efficiency, ASIM averages over 100,000 independent impacts at each energy, giving well-converged statistics. Fig. S4(b) presents the C sputtering yield as a function of $E_{\mathrm{i}}$ obtained from ASIM and MD. We can see that the ASIM results agree very well with the MD data, both in magnitude and in the overall trend.

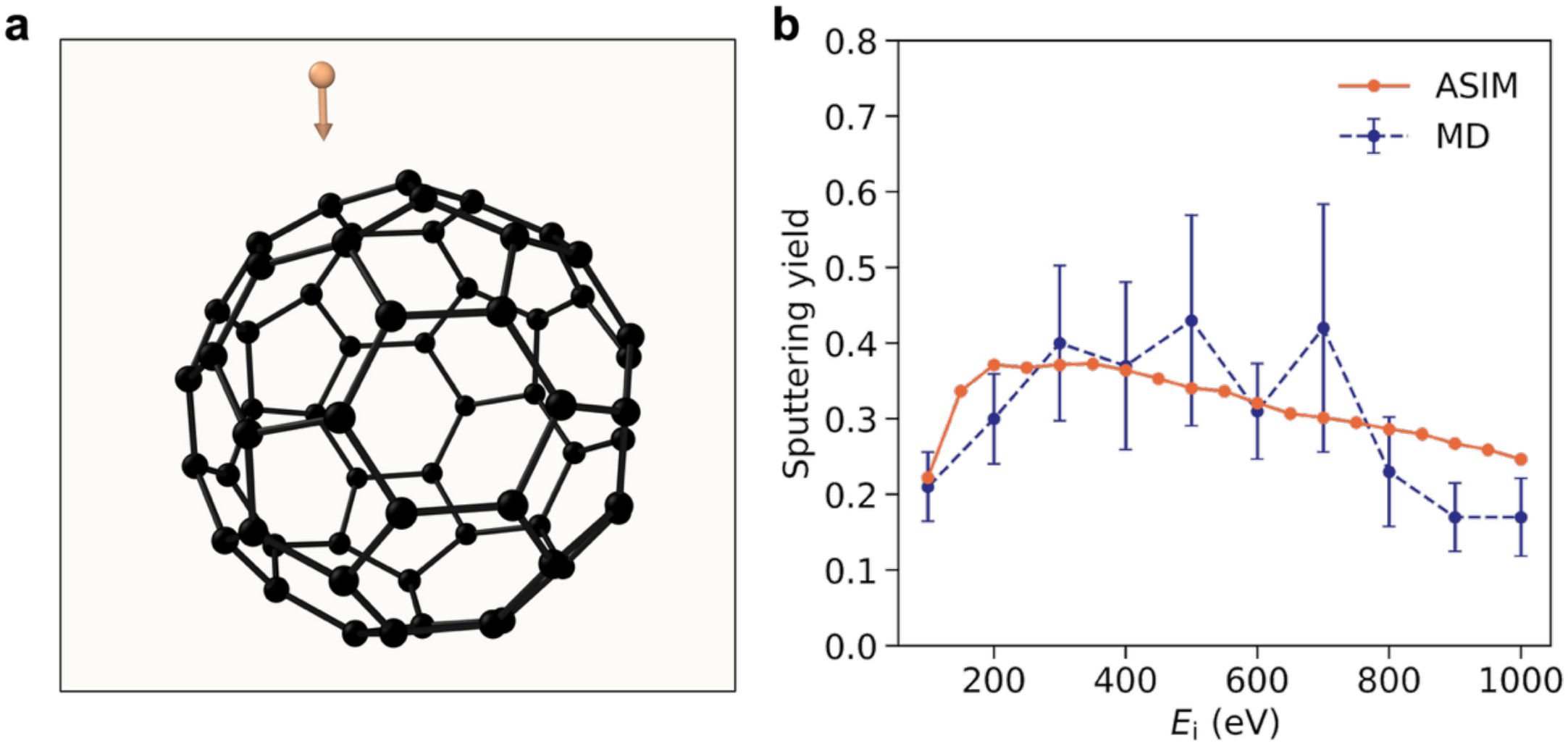

**Figure S4.** Ion irradiation of a 0D $C_{60}$ fullerene. (a) Schematic of a He ion incident on $C_{60}$. (b) C atom sputtering yield as a function of incident energy $E_{\mathrm{i}}$ obtained from ASIM and MD. Error bars for MD data denote the standard error of the mean over the 100 incidence events.